\documentclass[twocolumn,tighten]{aastex701}

\graphicspath{{./}{figures/}}

\newcommand{\lambdar}{\ensuremath{\lambda_R}}
\newcommand{\Reff}{\ensuremath{R_{\rm e}}}
\newcommand{\Msun}{\ensuremath{\mathrm{M}_\odot}}

\newcommand{\BAS}{\affiliation{Institute of Astronomy and National Astronomical Observatory, Bulgarian Academy of Sciences, 72 Tsarigradsko Chaussee Blvd., 1784 Sofia, Bulgaria}}
\newcommand{\Bonn}{\affiliation{Argelander-Institut f\"ur Astronomie, Universit\"at Bonn, Auf dem H\"ugel 71, 53121 Bonn, Germany}}
\newcommand{\Concepcion}{\affiliation{Departamento de Astronom\'ia, Universidad de Concepci\'on, Barrio Universitario, Concepci\'on, Chile}}
\newcommand{\DYNAVERSE}{\affiliation{Cluster of Excellence ``Our Dynamic Universe'' (DYNAVERSE), Institute of Physics I, University of Cologne, Z\"ulpicher Str. 77, 50937 Cologne, Germany}}

\newcommand{\IAC}{\affiliation{Instituto de Astrof\'isica de Canarias, C/ V\'ia L\'actea s/n, E-38205 La Laguna, Tenerife, Spain}}
\newcommand{\INAFCagliari}{\affiliation{INAF--Osservatorio Astronomico di Cagliari, Via della Scienza 5, 09047 Selargius (CA), Italy}}

\newcommand{\Maryland}{\affiliation{Department of Astronomy, University of Maryland, 4296 Stadium Drive, College Park, MD 20742, USA}}
\newcommand{\MINGAL}{\affiliation{Millennium Nucleus for Galaxies (MINGAL), Chile}}

\newcommand{\MPIfR}{\affiliation{Max-Planck-Institut f\"ur Radioastronomie, Auf dem H\"ugel 69, 53121 Bonn, Germany}}

\newcommand{\UDP}{\affiliation{Instituto de Estudios Astrof\'isicos, Facultad de Ingenier\'ia y Ciencias, Universidad Diego Portales, Av. Ej\'ercito Libertador 441, 8370191 Santiago, Chile}}
\newcommand{\UIUC}{\affiliation{Department of Astronomy, University of Illinois, 1002 West Green Street, Urbana, IL 61801, USA}}
\newcommand{\UNAMe}{\affiliation{Universidad Nacional Aut\'onoma de M\'exico, Instituto de Astronom\'ia, AP 70-264, 04510 Ciudad de M\'exico, M\'exico}}

\begin{document}

\title{The EDGE-CALIFA Survey: Linking Stellar Angular Momentum to the Molecular Gas Reservoir}

\author[
    orcid=0000-0003-1714-7415,
    sname={Earl},
    gname={Nicholas}
]{Nicholas~Earl}
\UIUC
\email[show]{nmearl2@illinois.edu}

\author[
    orcid=0000-0002-4235-7337,
    sname={French},
    gname={K. Decker}
]{K.~Decker~French}
\UIUC
\email{deckerkf@illinois.edu}

\author[
    orcid=0000-0002-7759-0585,
    sname={Wong},
    gname={Tony}
]{Tony~Wong}
\UIUC
\email{wongt@illinois.edu}

\author[
    orcid=0000-0002-5480-5686,
    sname={Bolatto},
    gname={Alberto D.}
]{Alberto~D.~Bolatto}
\Maryland
\email{bolatto@umd.edu}

\author[
    orcid=0000-0001-6498-2945,
    sname={Colombo},
    gname={Dario}
]{Dario~Colombo}
\Bonn
\MPIfR
\INAFCagliari
\DYNAVERSE
\email{dcolombo@uni-bonn.de}

\author[
    orcid=0000-0002-2262-5875,
    sname={Kalinova},
    gname={Veselina}
]{Veselina~Kalinova}
\MPIfR
\BAS
\email{kalinova@mpifr-bonn.mpg.de}

\author[
    orcid=0009-0008-5577-0922,
    sname={Kast},
    gname={Helene}
]{Helene~Kast}
\Bonn
\DYNAVERSE
\email{hkast@astro.uni-bonn.de}

\author[
    orcid=0009-0008-1239-9959,
    sname={Martinez-Lopez},
    gname={Jocabed}
]{Jocabed~Martinez-Lopez}
\Concepcion
\MINGAL
\email{jocmartinez2023@udec.cl}

\author[
    orcid=0000-0001-6444-9307,
    sname={Sanchez},
    gname={Sebastian F.}
]{Sebastian~F.~Sanchez}
\UNAMe
\IAC
\email{sfsanchez@astro.unam.mx}

\author[
    orcid=0000-0003-4209-1599,
    sname={Teng},
    gname={Yu-Hsuan}
]{Yu-Hsuan~Teng}
\Maryland
\email{yhteng@umd.edu}

\author[
    orcid=0000-0002-5877-379X,
    sname={Villanueva},
    gname={Vicente}
]{Vicente~Villanueva}
\UDP
\MINGAL
\email{vicente.avl365@gmail.com}


\begin{abstract}
Quiescent galaxies tend to have less molecular gas and less ordered stellar rotation than star-forming disks, yet it remains unclear how stellar angular momentum relates to gas mass, gas distribution, and star-formation efficiency. We measure \lambdar{}, a luminosity-weighted proxy for projected stellar specific angular momentum within one effective radius, for 291 CALIFA galaxies, of which 264 have integrated iEDGE CO observations that include 83 molecular-mass upper limits concentrated at low \lambdar{}. At fixed stellar mass, a fit including these limits predicts a sixfold increase in molecular mass from the lower to upper quartile of \lambdar{}. This relation weakens but remains significant when we account separately for morphology, quenching class, or light-weighted stellar age. In contrast, we find no statistically significant relation between star-formation efficiency and \lambdar{}, with the 95\% interval limiting the systematic change in depletion time across the same range to a factor of 1.7. Using resolved CARMA and ACA CO observations, we characterize the radial gas structure in a subset of 115 CO-bright galaxies that largely excludes the gas-poor population represented in the integrated sample. Within this subset, lower-\lambdar{} galaxies have shorter molecular scale lengths, more centrally concentrated gas, and higher peak surface densities, with no statistically significant relation between total molecular mass and \lambdar{}. We also compare the stellar and CO kinematic position angles, finding that their axes are generally aligned but that the offsets increase toward lower \lambdar{}. Our results link \lambdar{} more clearly to molecular gas mass and structure than to star-formation efficiency.
\end{abstract}


\section{Introduction}

Molecular gas fuels star formation, and galaxy-scale dynamics influence both the amount retained by a galaxy and its spatial distribution. The population sequence extends from gas-rich, star-forming disks to gas-poor, quiescent systems whose stellar bodies tend to be more centrally concentrated and pressure-supported \citep{cappellari2016,saintonge2017}. Local CO surveys show that both the ratio of molecular to stellar mass ($f_{\rm mol}\equiv M_{\rm mol}/M_\star$) and the molecular depletion time, given by the molecular gas mass divided by the star-formation rate ($t_{\rm dep}\equiv M_{\rm mol}/{\rm SFR}$), vary with stellar mass, morphology, and position relative to the star-forming main sequence \citep{saintonge2011,saintonge2017,saintonge2022,colombo20252,teng2026}. Resolved CO surveys further show that radial changes in molecular-gas availability and star-formation efficiency both contribute to suppressed star formation, while bars and spiral structure can redistribute molecular gas toward galaxy centers \citep{chown2019,villanueva2021,lin2022,yu2022,villaneuva2024,lin2026}. Some early-type and bulge-dominated galaxies retain molecular gas despite low or centrally suppressed star formation \citep{young2011,davis2014,martig2009}, making it necessary to distinguish the available molecular reservoir from the efficiency with which that reservoir forms stars \citep{bigiel2008,lilly2013}.

The balance between ordered stellar rotation and disordered motion provides a kinematic view of the structural progression from disks to increasingly concentrated, bulge-dominated systems. We quantify this balance using the projected angular-momentum proxy \lambdar{}, which combines luminosity-weighted stellar velocity and velocity-dispersion fields within a chosen aperture. Introduced with the SAURON integral-field survey, \lambdar{} was subsequently used by ATLAS$^{\rm 3D}$ to separate fast and slow rotators in the \lambdar{}--ellipticity plane \citep{emsellem2007,emsellem2011}. Larger integral-field samples find that \lambdar{} varies with morphology and stellar population age \citep{cappellari2016,obreschkow2014,graham2018}. In broadly targeted surveys such as CALIFA \citep{sanchez2012,sanchez2016dr3} and MaNGA \citep{bundy2015,wake2017}, spirals preferentially occupy the high-\lambdar{} regime and earlier-type systems accumulate at lower values \citep{graham2018,falcon-barroso2019}.

The radial and kinematic organization of molecular gas adds information about the processes that regulate galaxy growth. Gas-regulator models predict that changes in supply or retention will affect the reservoir more strongly than the depletion time \citep{lilly2013}, whereas morphological-quenching models predict that a massive stellar spheroid can stabilize a molecular-gas reservoir against collapse, reducing its star formation efficiency without first removing the gas \citep{martig2009,davis2014,gensior2020}. Compaction acts on the gas distribution by driving material inward as it loses angular momentum, producing a dense central phase that can drive bursts of star formation and may precede inside-out quenching \citep{tacchella2016,gonzalez_delgado2016,kalinova2021,arriagada_neira2025}. Conversely, the retention of specific angular momentum is associated with stable, extended disks in atomic-gas measurements and simulations \citep{obreschkow2016,lagos2017}. The relative orientation of stellar and molecular rotation further traces how the gas was acquired and settled: gas retained internally or accreted steadily should share the stellar rotation axis, although externally acquired or dynamically unsettled gas can produce large offsets and counter-rotation \citep{davis2011,young2011,barrera-ballesteros2015}. Gas supply should be reflected most directly in molecular content, morphological stabilization in star formation efficiency, compaction in radial gas structure, and external acquisition in stellar–gas kinematic alignment.

The EDGE--CALIFA survey combines resolved molecular-gas measurements from the Extragalactic Database for Galaxy Evolution (EDGE) with CALIFA stellar kinematics across a broad local sample. Using the Combined Array for Research in Millimeter-wave Astronomy (CARMA), EDGE mapped CO(1--0) across the optical disks of 126 CALIFA galaxies \citep{bolatto2017}, and a subsequent program with the Atacama Compact Array (ACA) has been adding additional resolved CO(2--1) observations \citep{villaneuva2024}. The integrated EDGE catalog (iEDGE) combines these interferometric surveys with Atacama Pathfinder EXperiment (APEX) measurements for 643 CALIFA galaxies and retains CO non-detections as upper limits \citep{colombo2020,colombo20251}. Previous EDGE--CALIFA work has measured radial variations in depletion time, molecular and stellar scale lengths, and the central molecular-gas concentrations associated with bars and spiral structure \citep{utomo2017,chown2019,villanueva2021,yu2022}. These studies also describe a continuous quenching sequence in which molecular gas fraction declines across quenching stages and central star formation efficiency decreases in retired populations \citep{kalinova2021,colombo20251,colombo20252}. Consistent global behavior appears in GBT--EDGE, where molecular depletion times increase as the specific star formation rate (sSFR) decreases from the star-forming main sequence, through the green valley, and onto the red sequence \citep{teng2026}. How these molecular-gas diagnostics vary across the \lambdar{} distribution has not yet been established.

In this paper, we use published CALIFA V1200 stellar velocity and velocity-dispersion maps \citep{falcon-barroso2017} and the corresponding stellar-kinematic catalog of \citet[][hereafter FB19]{falcon-barroso2019} to test whether \lambdar{} correlates with molecular-gas mass, molecular SFE, or both. The integrated analysis compares \lambdar{} with iEDGE molecular-gas content and star formation efficiency, retaining CO non-detections as censored measurements because their omission can alter the inferred scaling relations \citep{wong2024}. Resolved EDGE observations then establish whether the \lambdar{} sequence is also expressed in the radial distribution and kinematic alignment of the molecular gas.

Section~\ref{sec:data} describes the observations. Section~\ref{sec:methods} defines the \lambdar{} measurements and statistical methods, Sections~\ref{sec:results} and \ref{sec:discussion} present and interpret the results, and Section~\ref{sec:conclusions} summarizes our conclusions.

\section{Data}\label{sec:data}

\subsection{CALIFA stellar kinematics}

The CALIFA survey observed a diameter-selected sample of nearby galaxies ($0.005<z<0.03$) with the PMAS/PPak integral-field unit on the Calar Alto 3.5~m telescope, covering a hexagonal $74\arcsec\times64\arcsec$ field of view \citep{sanchez2012,sanchez2016dr3}. The observations used the broad-wavelength V500 setup at a spectral resolving power of $R\equiv\lambda/\Delta\lambda\simeq850$ and the higher-resolution V1200 setup at $R\simeq1650$. The V1200 stellar-kinematic maps analyzed by \citet{falcon-barroso2017,falcon-barroso2019} provide stellar velocity and velocity dispersion in Voronoi bins, with continuum flux sampled on $1\arcsec$ spatial elements. With an instrumental resolution of $2.3$~\AA\ FWHM, or $\sigma_{\rm inst}\simeq72\ {\rm km\,s^{-1}}$, compared with $\sigma_{\rm inst}\simeq139\ {\rm km\,s^{-1}}$ for V500, the V1200 maps provide more reliable dispersion measurements below approximately $100\ {\rm km\,s^{-1}}$.

The Falc\'on-Barroso catalog supplies the effective radii and stellar masses derived from SDSS growth curves and spectral-energy-distribution measurements, as well as morphological classifications, ellipticities, and photometric position angles measured from outer SDSS $r$-band isophotes. The stellar masses assume a Chabrier initial mass function \citep{chabrier2003}. The 291 galaxies with complete kinematic and photometric measurements define the parent sample.

\subsection{iEDGE multiwavelength catalog}

To connect stellar angular momentum to unresolved molecular gas content, we use the iEDGE catalog, which compiles homogenized CO measurements for 643 CALIFA galaxies from APEX, CARMA, and ACA observations \citep{colombo2020,bolatto2017,villaneuva2024,colombo20251}. The overlap with the 291-galaxy kinematic parent sample contains 264 galaxies. For the global CO measurements, iEDGE integrates the mapped CARMA and ACA emission and extrapolates the APEX single-pointing fluxes beyond the beam using a WISE $12\,\mu{\rm m}$-based aperture correction \citep{colombo20251}. We adopt the global molecular masses and gas fractions and calculate the molecular star-formation efficiency, ${\rm SFE}_{\rm mol}\equiv{\rm SFR}/M_{\rm mol}$. The global SFR is obtained by summing an extinction-corrected H$\alpha$ SFR map. iEDGE derives the attenuation from the Balmer decrement, masks spaxels with H$\alpha$ or H$\beta$ signal-to-noise below three or H$\alpha$ equivalent width below $6$~\AA, and removes emission classified as AGN-dominated on the Baldwin--Phillips--Terlevich diagram \citep{colombo20251}. In the absence of galaxy-level upper-limit flags, each positive finite SFR enters the analysis as a measurement. For CO non-detections, iEDGE calculates a $3\sigma$ integrated-flux upper limit from the spectral rms,
\begin{equation}
S_{\rm CO}<3\sigma_{\rm RMS}\sqrt{W_{50}\delta v},
\end{equation}
using a fiducial line width of $W_{50}=300\ {\rm km\,s^{-1}}$ and a channel width of $\delta v=30\ {\rm km\,s^{-1}}$. These flux limits are converted to upper limits on molecular mass using the same luminosity and CO-to-H$_2$ conversion prescriptions adopted for the detections \citep{colombo20251}.

The stellar masses and emission-line quantities in iEDGE are integrated from the CALIFA pyPipe3D maps, whose stellar-population basis assumes a Salpeter initial mass function \citep{salpeter1955,sanchez2016pipe3d,colombo20251}. Gas-phase metallicities use the \citet{pettini2004} O3N2 calibration in star-forming regions, with iEDGE adopting a mass--metallicity prescription where the emission lines do not support that calibration \citep{colombo20251}. The censored regressions use iEDGE stellar masses, whereas the rank correlation between stellar mass and \lambdar{} uses FB19 masses for the full kinematic sample. The quenching-state classifications follow the spatial H$\alpha$ equivalent-width scheme of \citet{kalinova2021}.

\subsection{Resolved CARMA--EDGE and ACA--EDGE observations}

The resolved analysis combines two non-overlapping EDGE--CALIFA subsamples: galaxies with resolved CARMA CO(1--0) observations (CARMA--EDGE) and galaxies with ACA CO(2--1) observations (ACA--EDGE). Matching the radial-profile catalogs to the 291 galaxies with usable V1200 kinematics yields 84 CARMA and 42 ACA galaxies before the profile-quality cuts summarized in Table~\ref{tab:sample_cuts}; no inclination cut is applied. The adopted $7\arcsec$ CARMA radial profiles and moment maps are paired with the $10\arcsec$ ACA observations, whose resolution is closest to CARMA among the available ACA reductions. For the galaxies in each subsample, these beams correspond to median physical resolutions of 2.1 and 3.3~kpc and span 0.8--4.4 and 1.1--5.7~kpc, respectively, using the distances adopted in the source profile tables. The profiles provide face-on molecular surface density, an annulus-specific $3\sigma$ CO detection limit, and cumulative molecular mass. The CARMA measurements adopt a Milky Way CO-to-H$_2$ conversion factor of $\alpha_{\rm CO}=4.3\ \Msun\,(\mathrm{K\,km\,s^{-1}\,pc^2})^{-1}$ including helium \citep{bolatto2013}. The ACA profile tables adopt a Galactic $\alpha_{\rm CO(1-0)}=4.4\ \Msun\,(\mathrm{K\,km\,s^{-1}\,pc^2})^{-1}$, including the mass contribution from helium and heavier elements, and a CO line ratio of $R_{21}={\rm CO}(2\mbox{--}1)/{\rm CO}(1\mbox{--}0)=0.65$. These assumptions give an effective $\alpha_{\rm CO(2-1)}=6.8\ \Msun\,(\mathrm{K\,km\,s^{-1}\,pc^2})^{-1}$.

The consolidated CARMA--EDGE and ACA--EDGE databases also provide peak stellar surface density and light-weighted stellar age from pyPipe3D fits based on single-stellar-population (SSP) templates \citep{lacerda2022,sanchez2016pipe3d}. For the peak-density comparison, we use the stellar surface-density product matched to the CO resolution of each survey.

\section{Methods}\label{sec:methods}

\subsection{Stellar angular momentum measurements}

We compute \lambdar{} from the Falc\'on-Barroso V1200 stellar velocity and velocity-dispersion maps using the luminosity-weighted definition introduced by \citet{emsellem2007},
\begin{equation}
\lambdar(<R) = \frac{\sum_i F_i R_i |V_i|}{\sum_i F_i R_i \sqrt{V_i^2 + \sigma_i^2}},
\end{equation}
where the sum runs over all spaxels within the chosen aperture, $F_i$ is the observed mean V1200 spaxel flux in arbitrary linear units, $R_i$ is the projected galactocentric radius, $V_i$ is the stellar line-of-sight velocity after subtraction of the systemic velocity, and $\sigma_i$ is the stellar velocity dispersion. Since $V_i$ measures only line-of-sight motion, \lambdar{} depends on viewing angle and can understate the intrinsic rotation of a nearly face-on galaxy, an effect placed in the context of observed ellipticity in Figure~\ref{fig:lambda_eps}. By construction, $0\leq\lambdar{}\leq1$, with larger values indicating a greater contribution from ordered line-of-sight rotation relative to random motion.

The \lambdar{} measurement uses an elliptical aperture whose semimajor axis is the cataloged \Reff{}, with the circular projected radius serving as the moment arm $R_i$. The systemic velocity is the flux-weighted mean inside this aperture, and the sum includes spaxels with valid kinematic fits, positive finite flux, and positive finite velocity dispersion. A comparison with the systemic velocity returned by \texttt{pafit} for the same aperture (Section~\ref{sec:pa_methods}) shows differences of only a few $\mathrm{km\,s^{-1}}$ for most galaxies, corresponding to changes in \lambdar{} of a few $10^{-3}$ or less. The sum is evaluated over individual spaxels using the velocity and dispersion measured for their corresponding Voronoi bin.

We propagate the reported velocity and dispersion errors with 500 Gaussian Monte Carlo draws per galaxy. Velocity and dispersion are independent measurements for each Voronoi bin and are repeated over its constituent spaxels in the map. Each realization draws one perturbed value per bin and assigns it to all associated spaxels, avoiding the false precision that would result from perturbing repeated pixels independently. Across the 291-galaxy parent sample, the formal \lambdar{} uncertainty has a median of 0.0068 and a 16th–84th percentile range of 0.0033–0.0145. The primary analysis uses projected \lambdar{} measured directly from the V1200 maps, without applying an empirical correction for seeing-induced beam smearing, following the formalism of FB19. For the typical CALIFA point-spread-function FWHM of approximately $2.5\arcsec$, $\sigma_{\rm PSF}/R_e$ spans 0.019--0.177 in our sample, with a median of 0.062. These values place the galaxies in the well-resolved regime, and $\sigma_{\rm PSF}/R_e$ has no statistically significant rank correlation with measured \lambdar{} ($\rho=-0.04$, $p=0.53$). The resulting measurements agree closely with the published FB19 values, with a median offset of $-0.005$ and a normalized median absolute deviation of 0.0065 across the 291-galaxy parent sample. Independent comparisons at $2\Reff{}$ and using $(V/\sigma)_e$ give normalized median absolute deviations of 0.009 and 0.012, respectively, supporting the adopted aperture and weighting conventions.

\subsection{Sample definition and data cuts}

Table~\ref{tab:sample_cuts} summarizes the nested analysis samples and their data-quality requirements. The integrated analysis matches the V1200 kinematic parent sample to iEDGE and retains both global CO detections and upper limits. Resolved mass and profile measurements require at least one annulus above its CO detection limit, with the sample for each structural metric set by the availability of the corresponding profile fit or stellar-population measurement. The age analysis requires a finite EDGE SSP measurement within \Reff{}, and the PA sample follows the central-CO and fit-reliability criteria described in Section~\ref{sec:pa_methods}.

\begin{deluxetable}{lc}
\tablecaption{Sample-selection summary.\label{tab:sample_cuts}}
\tablehead{
\colhead{Selection stage} & \colhead{$N$}
}
\startdata
Falc\'on-Barroso V1200 parent sample & 291 \\
Finite projected $\lambda_{R_e}$ & 291 \\
Matched integrated iEDGE CO sample & 264 \\
\quad Global CO detections & 181 \\
\quad Global CO upper limits & 83 \\
Resolved EDGE radial-profile sample & 126 \\
\quad At least one detected CO annulus & 115 \\
Finite EDGE SSP light-weighted ages & 147 \\
Usable stellar--CO PA sample & 120 \\
\quad Reliable stellar and CO PA fits & 104 \\
\enddata
\tablecomments{The integrated detection classification follows the iEDGE catalog: a finite global molecular-mass uncertainty denotes a detection. The resolved sample includes 79 CARMA and 36 ACA galaxies with at least one annulus above its CO detection limit. Reliable PA pairs require both the stellar and CO fits to have an axis-contrast ratio of at least 1.2 and a formal PA uncertainty no larger than $30^\circ$; Section~\ref{sec:pa_methods} describes these criteria.}
\end{deluxetable}

\subsection{Censored rank tests and regressions}

We use Spearman rank correlations for quantities measured without censoring. An iEDGE non-detection gives an upper bound on molecular mass and molecular gas fraction and, through ${\rm SFE}_{\rm mol}={\rm SFR}/M_{\rm mol}$, a lower bound on SFE. Restricting the analysis to detections would preferentially remove gas-poor galaxies.

We test for a monotonic association with the generalized Kendall $\tau$ statistic for censored astronomical data \citep{isobe1986}. The test compares galaxy pairs to determine whether the member with larger \lambdar{} also tends to have a larger or smaller gas measurement, retaining only pairs whose ordering remains known despite a limit. Two detections can always be ordered, and a detection above another galaxy's upper limit is also orderable. Pairs with ambiguous ordering contribute no direction to the statistic; lower limits follow the reversed inequalities. Positive $\tau$ indicates that the response tends to increase with \lambdar{}, and negative $\tau$ indicates a decrease. We determine the two-sided significance from 500 random permutations of \lambdar{} that preserve the measurements and censoring pattern, giving a minimum reportable probability of $1/501\simeq0.002$. This rank test requires no distributional model for the unobserved CO values.

To estimate slopes and include additional predictors, we fit a Gaussian censored regression using a Tobit-family likelihood \citep{tobin1958}. For example, a galaxy reported as $\log(M_{\rm mol}/\Msun)<8.5$ contributes the total model probability below 8.5, and model predictions substantially above that limit receive little likelihood. For a logarithmic response $y_i$, the latent model is
\begin{equation}
 y_i = \mu_i+\epsilon_i,
 \qquad \epsilon_i\sim\mathcal{N}(0,\sigma^2).
\end{equation}
Here $i$ indexes the galaxies, $y_i$ is the logarithmic response, $\mu_i$ is its linear prediction from \lambdar{} and any control variables, and $\epsilon_i$ is the residual. The notation $\mathcal{N}(0,\sigma^2)$ denotes a normal distribution with zero mean and standard deviation $\sigma$. A detection contributes the normal probability density at its measured value. An upper limit $L_i$ contributes the integrated probability below the censoring boundary,
\begin{equation}
 \mathcal{L}_i=P(y_i\leq L_i\mid\mu_i)
 =\Phi\!\left(\frac{L_i-\mu_i}{\sigma}\right),
\end{equation}
where $\Phi$ is the cumulative distribution function of the standard normal distribution. An SFE lower limit contributes the complementary probability above its boundary. The fit never assigns a non-detection the value of its limit and uses only the inequality supplied by that limit.

The censored regression estimates how strongly the response changes with \lambdar{} and whether that relation remains after accounting for other galaxy properties. It assumes a linear mean relation with constant Gaussian scatter in the logarithmic response and treats the censoring boundaries as exact. The model omits uncertainty in the limits and any gradual variation in detection probability near the CO threshold. The censored Kendall test checks the direction of the trend without these Gaussian assumptions. Our primary regression controls for stellar mass, and separate models add either four broad morphological classes or the six iEDGE quenching classes. The reported \lambdar{} coefficient gives the change in the logarithmic response per unit \lambdar{} at fixed values of the included controls.

\subsection{Quenching stages and light-weighted age}

The Quenching Stages and Nuclear Activity (QueStNA) scheme combines a quenching-stage classification based on the spatial pattern of H$\alpha$ equivalent width with a nuclear-activity classification \citep{kalinova2021}. Our analysis uses its six quenching stages: star-forming (SF), quiescent-nuclear-ring (QnR), centrally quiescent (cQ), mixed (MX), nearly retired (nR), and fully retired (fR). For the rank and transition tests, we order the classes as SF--QnR--cQ--MX--nR--fR following \citet{kalinova2021}. For the iEDGE galaxies, the median logarithmic SFR offset from the \citet{cano_diaz2016} star-forming main sequence decreases across the adopted class ordering. The adopted order is an ordinal description of galaxy populations, with absolute ages and individual trajectories left unspecified. QnR and cQ describe different spatial patterns whose relative temporal order is uncertain.

For the stellar-population comparison, we calculate the continuum-flux-weighted mean of the pixel-level EDGE SSP light-weighted stellar age, expressed as $\log_{10}(t_{\rm LW}/{\rm yr})$, within one cataloged \Reff{}. Aperture ages are available for 147 galaxies and are independent of the FB19 velocity and velocity-dispersion maps used to measure \lambdar{}. Class summaries use ordinary medians for \lambdar{} and age. Molecular gas fraction and depletion time contain upper limits, for which we use the reverse Kaplan--Meier estimator \citep{isobe1986}. This nonparametric estimator reverses the measured variable, applies the standard Kaplan--Meier estimator to the resulting right-censored data, and transforms the inferred distribution back to its original scale. An upper limit therefore constrains the true value to lie below its boundary without assigning the galaxy a value at that boundary. We omit the molecular-gas median when more than half of a class is censored.

We quantify the depletion-time differences with a censored Gaussian regression that includes linear and quadratic terms in centered $\log M_\star$ together with quenching class, using SF as the reference. The quadratic term accounts for curvature in the depletion-time--mass relation and improves the Akaike information criterion (AIC; \citealt{akaike1974}) by 6.3 relative to a model with linear mass dependence alone. The AIC compares model fit while penalizing the addition of free parameters, with smaller values preferred. A CO non-detection enters as an upper limit on $t_{\rm dep}=M_{\rm mol}/{\rm SFR}={\rm SFE}_{\rm mol}^{-1}$. We also calculate a censored Kendall statistic against the adopted stage rank. Since both the quenching-stage classification and the Balmer-decrement SFR are derived from H$\alpha$ emission, the tendency for weak-emission classes to have low SFRs and long depletion times at a given molecular mass partly follows from the construction of these quantities. The fitted stage offsets describe differences among the classes but cannot independently establish changes in SFE.

\subsection{Stellar--CO kinematic alignment}\label{sec:pa_methods}

For galaxies with both a stellar V1200 velocity field and a CO moment-1 map, we derive global kinematic position angles (PAs) using the \texttt{pafit} Python package\footnote{\url{https://pypi.org/project/pafit/}} \citep{Krajnovic2006}. All CO PAs used in the alignment analysis come from direct fits to CARMA or ACA moment maps. The stellar and CO maps are registered in a common on-sky frame, with each velocity field expressed relative to its systemic velocity before fitting. Inclusion in the PA sample requires at least one valid CO pixel inside the centered $1\Reff$ ellipse, preventing an offset CO feature from being compared with an unrelated part of the stellar body. The axis-contrast ratio compares the flux- or CO-intensity-weighted velocity difference between opposite sides of the fitted major axis with the corresponding difference along its perpendicular, measuring how distinctly the observed velocity field defines an axis. The ratio is measured from the beam-smoothed velocity field without an explicit resolution correction. Reliable PA fits have a finite axis-contrast ratio of at least 1.2 and a finite formal uncertainty no larger than $30^\circ$. A central-CO pair for which either the stellar or CO fit fails these criteria is retained as tentative, and a pair without central CO is excluded.

We define the primary stellar--CO misalignment $\Psi_{\star-{\rm CO}}$ as the axial angle between the two fitted PAs. For
\begin{equation}
\Delta {\rm PA}=|{\rm PA}_\star-{\rm PA}_{\rm CO}|\pmod{180^\circ},
\end{equation}
the folded misalignment is
\begin{equation}
\Psi_{\star-{\rm CO}}=\min(\Delta {\rm PA},180^\circ-\Delta {\rm PA}),
\end{equation}
which lies on $0^\circ$--$90^\circ$ and discards the fitted receding-side sense. The directed PA separation on $0^\circ$--$180^\circ$ serves as an initial screen for opposite rotation. For the field comparison, each CO pixel is assigned to the nearest stellar spaxel within $2\arcsec$, and the matched CO velocities are reduced to one median per independent stellar Voronoi bin. Stellar bins with formal velocity errors above both $30\ {\rm km\,s^{-1}}$ and five times the galaxy median are excluded. A rotation-sense classification requires at least six matched bins and a correlation sign that remains unchanged as each bin is removed in turn. We use Spearman correlations to measure the variation of $\Psi_{\star-{\rm CO}}$ with \lambdar{}, repeat the calculation for reliable PA pairs, and calculate partial rank correlations controlling for the stellar-PA uncertainty.

\section{Results}\label{sec:results}

\subsection{The stellar angular momentum sequence in EDGE--CALIFA}

\begin{figure}
    \centering
    \includegraphics[width=\columnwidth]{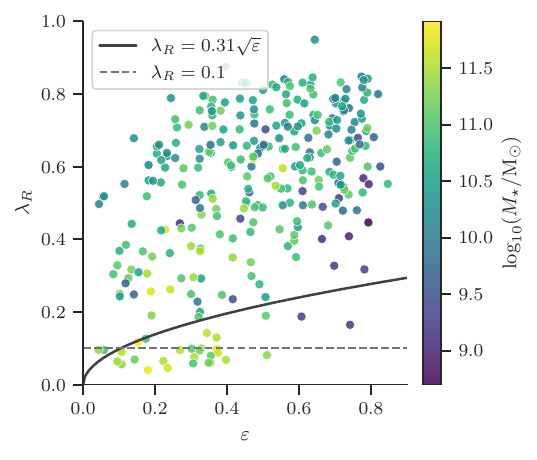}
    \caption{Projected stellar angular momentum \lambdar{} within one effective radius as a function of Falc\'on-Barroso catalog ellipticity. The figure includes all 291 galaxies in the kinematic parent sample. Points are colored by Falc\'on-Barroso stellar mass. The solid curve is the empirical slow-rotator boundary $\lambda_R=0.31\sqrt{\varepsilon}$ from \citet{emsellem2011}, and the dashed line marks $\lambda_R=0.1$. Fast rotators dominate the sample, which nevertheless retains a measurable low-\lambdar{} tail.}
    \label{fig:lambda_eps}
\end{figure}

To place the sample in its kinematic context, Figure~\ref{fig:lambda_eps} shows the 291 galaxies in the \lambdar{}--ellipticity plane. The sample spans $0.040<\lambdar<0.950$, with a median of 0.590. Twenty-one galaxies have \lambdar$<0.1$, and 27 lie below the empirical slow-rotator boundary $\lambdar=0.31\sqrt{\varepsilon}$ proposed by \citet{emsellem2011}, where $\varepsilon$ is the observed ellipticity. Fast rotators dominate the sample, with a measurable low-angular-momentum tail. The positive correlation with ellipticity is consistent with the projected disk sequence reported by \citet{falcon-barroso2019}.

\begin{figure}
    \centering
    \includegraphics[width=\columnwidth]{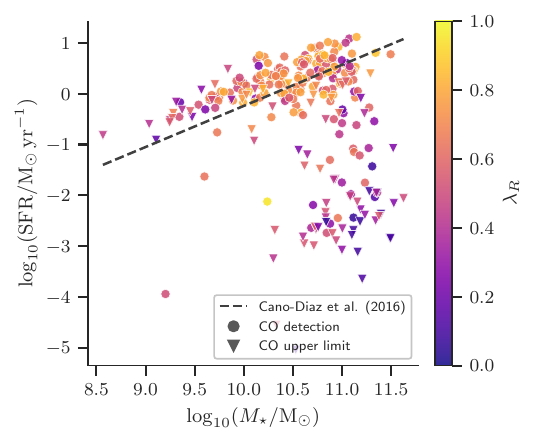}
    \caption{Star-forming main-sequence context for \lambdar{}. The figure includes 261 galaxies with finite iEDGE stellar mass, global SFR, and \lambdar{}. Points are colored by \lambdar{}, with the integrated CALIFA relation from \citet{cano_diaz2016} shown as a dashed line. Marker shapes distinguish CO detections and upper limits in the CO measurements. Larger \lambdar{} values occur preferentially near the star-forming sequence, although the star-forming population spans a broad range of \lambdar{}.}
    \label{fig:sfms}
\end{figure}

Across the sample, \lambdar{} correlates negatively with stellar mass and positively with both SFR and sSFR, as quantified by the Spearman statistics in Table~\ref{tab:corr_summary}. Figure~\ref{fig:sfms} places these trends in the SFR--mass plane, where galaxies with larger \lambdar{} tend to lie closer to the star-forming sequence, although the star-forming population itself spans a broad range of \lambdar{}. Gas-phase metallicity shows no statistically significant correlation with \lambdar{}.

\begin{deluxetable*}{lccccc}[htbp]
\tablecaption{Integrated rank correlations with projected \lambdar{}.\label{tab:corr_summary}}
\tablehead{
\colhead{Quantity} & \colhead{Method} & \colhead{Statistic} & \colhead{$p$} & \colhead{$N_{\rm meas}$} & \colhead{$N_{\rm lim}$}
}
\startdata
$\log_{10}(M_{\star,{\rm FB19}}/M_\odot)$ & Spearman & $-0.384$ & $1.2\times10^{-11}$ & 291 & 0 \\
$\log_{10}{\rm SFR}$ & Spearman & $+0.560$ & $6.2\times10^{-23}$ & 261 & 0 \\
$\log_{10}{\rm sSFR}$ & Spearman & $+0.380$ & $2.1\times10^{-10}$ & 261 & 0 \\
Ellipticity & Spearman & $+0.457$ & $2.1\times10^{-16}$ & 291 & 0 \\
Gas metallicity & Spearman & $-0.058$ & $0.346$ & 264 & 0 \\
$\log_{10}(M_{\rm mol}/M_\odot)$ & Censored Kendall & $+0.297$ & $\leq0.002$ & 181 & 83 \\
$\log_{10} f_{\rm mol}$ & Censored Kendall & $+0.294$ & $\leq0.002$ & 181 & 83 \\
$\log_{10}(\mathrm{SFE}_{\rm mol}/\mathrm{yr}^{-1})$ & Censored Kendall & $+0.013$ & $0.707$ & 180 & 81 \\
\enddata
\tablecomments{The statistic is Spearman $\rho$ for fully observed quantities and censored Kendall $\tau$ for CO quantities. The CO quantities enter the tests in logarithmic form; this monotonic transformation leaves their rank ordering unchanged. $N_{\rm meas}$ and $N_{\rm lim}$ give the numbers of measurements and limits. Censored Kendall significance is derived from 500 permutations, with $p\leq0.002$ marking the permutation floor.}
\end{deluxetable*}

\subsection{Integrated molecular gas content}

\begin{figure*}[htbp]
    \centering
    \includegraphics[width=\textwidth]{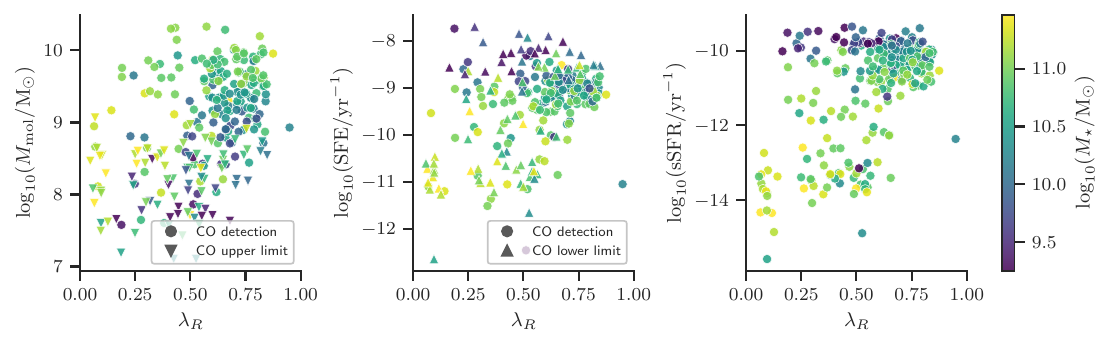}
    \caption{Integrated molecular-gas and star-formation relations with \lambdar{}. Circles denote CO detections, downward triangles denote upper limits on molecular mass, and upward triangles denote the corresponding lower limits on SFE. Points are colored by iEDGE stellar mass; the tendency for lower-\lambdar{} galaxies to be more massive motivates the stellar-mass control used in the censored regressions. 
    The rank tests for the quantities shown here find significant increases in $M_{\rm mol}$ and sSFR with \lambdar{}, with no measurable relation between $\mathrm{SFE}_{\rm mol}$ and \lambdar{}. The sSFR panel is uncensored and includes every positive cataloged rate.}
    \label{fig:censored_co}
\end{figure*}

Across the integrated sample, galaxies with larger \lambdar{} contain more molecular gas, whereas star-formation efficiency shows no statistically significant relation with \lambdar{}. Figure~\ref{fig:censored_co} shows that the upper limits on molecular mass are concentrated at low \lambdar{}, making their inclusion important for characterizing the gas-poor end of the relation. The censored Kendall tests in Table~\ref{tab:corr_summary} find significant positive correlations of \lambdar{} with molecular mass and molecular gas fraction, and the censored regressions in Table~\ref{tab:co_regressions} retain these relationships after controlling for stellar mass. The SFE statistics remain consistent with zero in both analyses. At fixed stellar mass, the fitted relation predicts a 0.76 dex increase in $M_{\rm mol}$ between the 25th and 75th percentiles of \lambdar{} (0.431--0.720), equivalent to a factor of approximately six. We quote this interval because few galaxies lie near the endpoints of the full \lambdar{} range.

\begin{deluxetable*}{lccccccc}[htbp]
\tablecaption{Censored regressions of logarithmic integrated CO quantities with projected \lambdar{}.\label{tab:co_regressions}}
\tablehead{
\colhead{Response} & \colhead{Sample} & \colhead{Controls} & \colhead{$N_{\rm det}/N_{\rm lim}$} & \colhead{$\beta_{\lambda_R}$} & \colhead{$p_{\lambda_R}$} & \colhead{Ref.} & \colhead{$\Delta \beta_{\lambda_R}$}
}
\startdata
$\log_{10}(M_{\rm mol}/M_\odot)$ & Full & None & 181/83 & $+2.51\pm0.29$ & $1.2\times10^{-17}$ & 1 & \nodata \\
$\log_{10}(M_{\rm mol}/M_\odot)$ & Full & $\log M_\star$ & 181/83 & $+2.65\pm0.27$ & $1.0\times10^{-22}$ & 2 & $+6\%\ {\rm vs.}\ 1$ \\
$\log_{10}(M_{\rm mol}/M_\odot)$ & Full & $\log M_\star+$ morphology & 181/83 & $+1.40\pm0.29$ & $1.6\times10^{-6}$ & \nodata & $-47\%\ {\rm vs.}\ 2$ \\
$\log_{10}(M_{\rm mol}/M_\odot)$ & Full & $\log M_\star+$ quenching class & 181/83 & $+0.98\pm0.25$ & $8.0\times10^{-5}$ & \nodata & $-63\%\ {\rm vs.}\ 2$ \\
\tableline
$\log_{10}(M_{\rm mol}/M_\odot)$ & Age overlap & $\log M_\star$ & 131/16 & $+1.63\pm0.28$ & $6.6\times10^{-9}$ & 3 & \nodata \\
$\log_{10}(M_{\rm mol}/M_\odot)$ & Age overlap & $\log M_\star+\log t_{\star,{\rm LW}}$ & 131/16 & $+1.16\pm0.26$ & $6.3\times10^{-6}$ & \nodata & $-29\%\ {\rm vs.}\ 3$ \\
\tableline
$\log_{10} f_{\rm mol}$ & Full & None & 181/83 & $+2.93\pm0.28$ & $3.3\times10^{-25}$ & 4 & \nodata \\
$\log_{10} f_{\rm mol}$ & Full & $\log M_\star$ & 181/83 & $+2.65\pm0.27$ & $1.0\times10^{-22}$ & \nodata & $-10\%\ {\rm vs.}\ 4$ \\
\tableline
$\log_{10}(\mathrm{SFE}_{\rm mol}/\mathrm{yr}^{-1})$ & Full & None & 180/81 & $+0.25\pm0.29$ & $0.385$ & \nodata & \nodata \\
$\log_{10}(\mathrm{SFE}_{\rm mol}/\mathrm{yr}^{-1})$ & Full & $\log M_\star$ & 180/81 & $+0.27\pm0.26$ & $0.295$ & \nodata & \nodata \\
\enddata
\tablecomments{The coefficient $\beta_{\lambda_R}$ gives the change in logarithmic response per unit \lambdar{} at fixed controls. Rows with no controls are univariate censored regressions; rows with $\log M_\star$ retain the same response and add iEDGE stellar mass as a control. Here $\log M_\star$ denotes $\log_{10}(M_{\star,{\rm iEDGE}}/M_\odot)$, and $\log t_{\star,{\rm LW}}$ denotes $\log_{10}(t_{\star,{\rm LW}}/\mathrm{yr})$. The ``Ref.'' column identifies baseline regressions. The final column gives the signed fractional change in $\beta_{\lambda_R}$ relative to the numbered baseline listed after ``vs.'' No relative change is quoted for SFE because both coefficients are consistent with zero. The identity $\log f_{\rm mol}=\log M_{\rm mol}-\log M_\star$ algebraically links the matching $M_{\rm mol}$ and $f_{\rm mol}$ coefficients, making their agreement a consistency check on the regression.}
\end{deluxetable*}

The rank results are insensitive to the effects of the deprojection described in FB19 Appendix A. Replacing the projected measurement with the deprojected estimate changes $\tau$ from 0.297 to 0.309 for $M_{\rm mol}$, from 0.294 to 0.298 for $f_{\rm mol}$, and from 0.013 to 0.023 for SFE, whose association with \lambdar{} remains statistically insignificant ($p=0.48$). Excluding the 13 integrated-sample galaxies with FB19 inclinations below $30^\circ$ similarly gives $\tau=0.292$ for $M_{\rm mol}$ and 0.291 for $f_{\rm mol}$, with no significant SFE relation ($p=0.33$).

The absence of a detected SFE trend has limited precision, with its 95\% interval allowing depletion times to differ by as much as a factor of 1.7 across the central half of the \lambdar{} distribution and by a factor of five at the sparsely sampled endpoints.

\begin{figure*}[htbp]
    \centering
    \includegraphics[width=\textwidth]{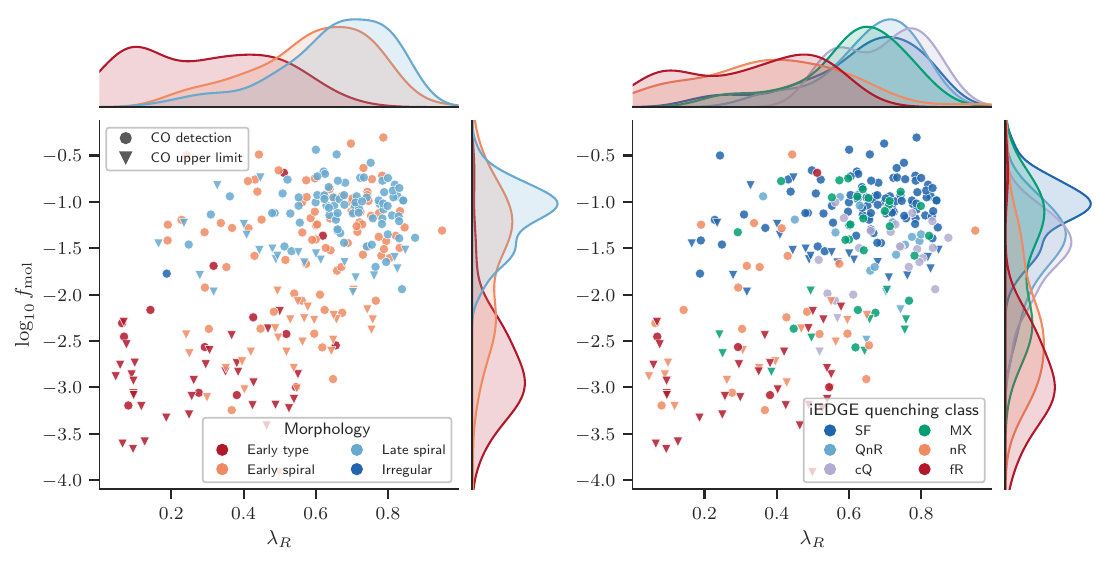}
    \caption{Molecular gas fraction against \lambdar{}, split by Falc\'on-Barroso morphology (left) and iEDGE quenching class (right). Circles are detections and triangles are upper limits. Marginal densities show the class distributions in \lambdar{} and molecular gas fraction, with star-forming and retired galaxies concentrated near opposite ends of both distributions. The adjusted regressions retain stellar mass as a control and add either morphology or quenching class. Relative to the stellar-mass-controlled model, the \lambdar{} coefficient decreases by 47\% and 63\%, respectively, and remains significant in both models. These reductions show that broad population differences account for much of the pooled relation. At fixed stellar mass and class, galaxies with larger \lambdar{} retain higher molecular gas fractions.}
    \label{fig:class_fmol}
\end{figure*}

We compare galaxies across morphological and quenching-stage classes to determine how much of the gas-content relation follows from population differences. Figure~\ref{fig:class_fmol} places early types and retired classes at low \lambdar{} and low $f_{\rm mol}$, with spirals and star-forming classes extending to larger values of both quantities. The baseline censored regression models $\log M_{\rm mol}$ as a function of \lambdar{}, with $\log M_\star$ as the sole control variable. We then fit two expanded models that retain the stellar-mass control and include either four broad morphological classes or six quenching classes as categorical covariates. Relative to the baseline $\lambdar{}$ coefficient, including the morphology reduces the coefficient by 47\%, and including quenching class reduces it by 63\%. Quenching class therefore captures a larger share of the covariance between \lambdar{} and $M_{\rm mol}$ in these models. The remaining coefficients show a significant residual association between \lambdar{} and $M_{\rm mol}$ after controlling for stellar mass together with either morphology or quenching class.

To test whether stellar age accounts for part of the molecular-gas relation associated with \lambdar{}, we fit two censored regressions to the same 147 galaxies with light-weighted ages and integrated CO measurements. This overlap contains 131 CO detections and 16 upper limits and is more CO-rich and less censored than the full sample. We compare coefficients only between fits to these same galaxies. The stellar-mass-only model gives a \lambdar{} coefficient of $1.63\pm0.28$, and the age-adjusted model retains the mass control, adds the mean light-weighted age within one \Reff{}, and gives $1.16\pm0.26$ ($p=6.3\times10^{-6}$). The 29\% reduction measures the effect of adding age with sample membership fixed. The positive \lambdar{}--$M_{\rm mol}$ association remains statistically significant after age is included. 

Stellar mass does not explain the positive association between \lambdar{} and molecular mass, with the fitted coefficient changing from 2.51 to 2.65 when we add the mass control. Adding morphology, quenching class, or light-weighted stellar age separately reduces the mass-controlled coefficient, although the association remains significant in each corresponding sample.

\subsection{Quenching-stage trends}

\begin{figure*}[htbp]
    \centering
    \includegraphics[width=\textwidth]{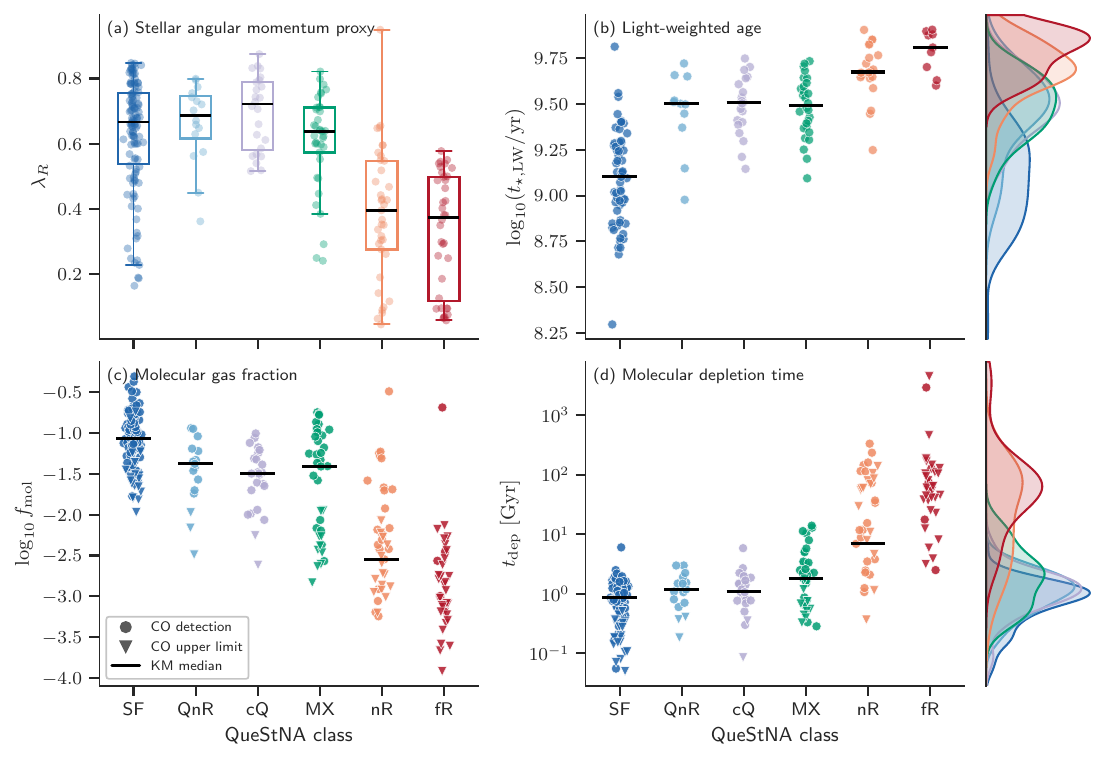}
    \caption{Stellar and molecular properties across the six quenching stages. Panels show (a) projected \lambdar{}, (b) the EDGE SSP light-weighted log stellar age within one \Reff{}, (c) molecular gas fraction, and (d) molecular depletion time in Gyr on a logarithmic scale. The marginal densities beside panels (b) and (d) combine the plotted measurements and upper-limit values and are normalized independently for each class. The age sample sizes from SF through fR are 59, 11, 20, 28, 20, and 9. Circles denote CO detections and downward triangles denote upper limits in panels (c) and (d). Black lines give the ordinary class median in panels (a) and (b) and the reverse Kaplan--Meier median in panels (c) and (d). No fR medians are shown in panels (c) and (d) because more than half of that class is censored. The intermediate classes are older and have lower molecular gas fractions than the star-forming class, whereas the largest differences in \lambdar{} and depletion time occur between the mixed and nearly retired classes.}
    \label{fig:quenching_stages}
\end{figure*}

We compare the six quenching stages to locate changes in stellar kinematics and molecular-gas properties along the adopted ordering. Figure~\ref{fig:quenching_stages} shows projected stellar specific angular momentum, light-weighted age, molecular gas fraction, and depletion time for each class. Within the Falc\'on-Barroso overlap, the decline in molecular gas fraction and increase in depletion time reproduce the trends reported for the full iEDGE sample by \citet{colombo20252}; here they provide matched-sample context for the \lambdar{} and light-weighted-age comparisons. The intermediate classes have older stellar populations and lower molecular gas fractions than SF galaxies, with median \lambdar{} remaining between 0.64 and 0.72 from SF through MX. The largest class-to-class differences in \lambdar{} and depletion time occur between MX and nR, with median \lambdar{} reaching 0.40 in nR and 0.37 in fR. Relative to SF, the nR median gas fraction is lower by 1.5 dex and its depletion time is longer by 0.9 dex. The fR molecular medians are unconstrained because 31 of its 36 galaxies are CO upper limits.

To locate the main transition in \lambdar{}, we fit a single step after each possible class boundary and select the model with the lowest AIC. The scan places the preferred transition after MX. Repeating it after exchanging QnR and cQ and after omitting both classes selects the same boundary, showing that its location is insensitive to their uncertain temporal ordering. 

Our censored analysis finds that depletion time increases along the adopted stage sequence ($\tau=+0.281$, $p\leq0.002$), consistent with the efficiency decline reported in the iEDGE studies \citep{colombo20251,colombo20252}. The fixed-mass regression measures depletion times about 1 dex longer in nR and fR than in SF, with the fR estimate based on 5 CO detections and 30 limits; one fR galaxy with a CO upper limit lacks a usable SFR. QnR and cQ show no measurable offset from SF, and the smaller MX difference is marginal. The shared use of H$\alpha$ emission in the class definition and SFR map partly couples this separation to the construction of both quantities.

Light-weighted stellar age rises overall across the adopted stage sequence, from a median $\log_{10}(t_{\star,\mathrm{LW}}/\mathrm{yr})$ of 9.10 in SF to 9.81 in fR. Among the 147 galaxies with EDGE SSP measurements, older light-weighted stellar ages are associated with lower \lambdar{}, and the relation remains after controlling for stellar mass (partial $\rho=-0.309$, $p=1.5\times10^{-4}$). The intermediate classes combine older stellar populations than SF galaxies with comparatively high \lambdar{}. The largest class-to-class decline in \lambdar{} appears later, between MX and nR.

\subsection{Resolved CO selection and molecular gas structure}

\begin{figure*}[htbp]
    \centering
    \includegraphics[width=\textwidth]{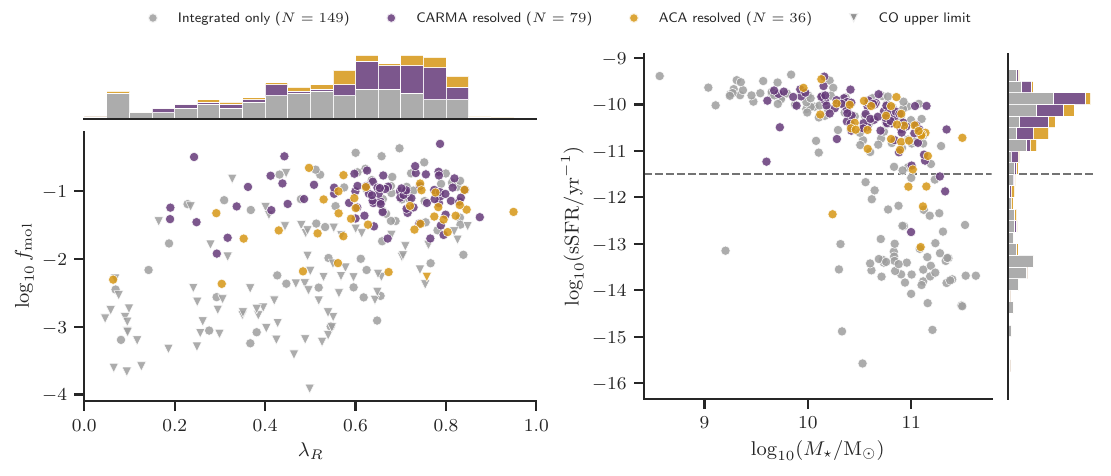}
    \caption{Selection of the resolved CO subset. The left panel shows integrated molecular gas fraction against \lambdar{}, with downward triangles marking CO upper limits. The right panel shows sSFR against iEDGE stellar mass; the dashed line marks $\log_{10}({\rm sSFR}/{\rm yr}^{-1})=-11.5$. Color distinguishes galaxies with integrated measurements only from those with resolved CARMA or ACA profiles, and the stacked histograms show the composition of the \lambdar{} and sSFR distributions. Galaxies with resolved CO profiles are concentrated in the gas-rich, star-forming part of the integrated sample, with few members in its gas-poor or low-sSFR tail.}
    \label{fig:selection}
\end{figure*}

The resolved profiles extend the integrated analysis by testing whether \lambdar{} is associated with the radial structure of the detected molecular gas, in addition to its total molecular mass. This analysis uses a separate subset of 115 galaxies with at least one detected CO annulus. Figure~\ref{fig:selection} places this resolved-CO subset within the integrated sample in the \lambdar{}--$f_{\rm mol}$ and mass--sSFR planes. These galaxies are primarily on the main sequence, with fewer quiescent systems than the integrated sample. The median \lambdar{} is 0.66 in the resolved subset and 0.60 in the integrated sample. Despite the similar overall range, only 10\% of the resolved subset lies below $\lambdar=0.4$, compared with 21\% of the integrated sample.

This selection removes nearly all CO upper limits, including the gas-poor systems that help define the integrated relation. Restricting the generalized censored Kendall test of \lambdar{} versus iEDGE integrated molecular mass to these 115 galaxies gives $\tau=0.042$ and $p=0.50$ from 114 detections and one upper limit. The corresponding full-sample result is $\tau=0.297$ and $p\leq0.002$. The resolved subset is suited to measuring the distribution of detected molecular gas, with its restricted population leaving the global relation between \lambdar{} and gas supply untested.

Having established the selection of the resolved sample, we construct the structural measurements from CO profiles azimuthally averaged in concentric elliptical annuli defined by the adopted galaxy center, position angle, and inclination. An annulus is classified as detected when its mean CO intensity exceeds its tabulated detection limit. We recover annular molecular masses by differencing adjacent values in the cumulative-mass profiles supplied with the CARMA--EDGE and ACA--EDGE radial-profile tables. Annuli without detected CO are assigned zero mass before the profile is summed outward again, preventing noise-dominated outskirts from contributing to the inferred total or half-mass radius.

Size, concentration, and surface density capture different, though related, aspects of molecular-gas structure. The half-mass radius normalized by \Reff{} and an exponential scale length $h_R$ fitted to detected annuli describe radial extent. We report $h_R$ in kpc and as $h_R/R_e$ to separate the physical size of the molecular disk from its extent relative to the optical body of the galaxy. The mass fraction inside $0.5\Reff$ and the ratio of molecular mass inside $0.5\Reff$ to that between $0.5\Reff$ and $1.5\Reff$ measure how strongly the gas is weighted toward the center without assuming an exponential profile. Peak molecular surface density $\Sigma_{{\rm mol,peak}}$ and its ratio to the CO-resolution-matched stellar peak from EDGE SSP determine whether a compact distribution also reaches a higher molecular density relative to the stars. Total molecular mass is summed over the detected annuli.

Partial correlations test the sensitivity of these structural relations to observational coverage. The first calculation controls for the number of detected rings, which reflects both observing depth and physical CO extent. The second jointly controls for ring count, survey, and beam size normalized by \Reff{}, accounting for the angular-resolution dependence of quantities such as peak surface density. These calculations leave the structural measurements fixed.

\begin{figure*}[htbp]
    \centering
    \includegraphics[width=\textwidth]{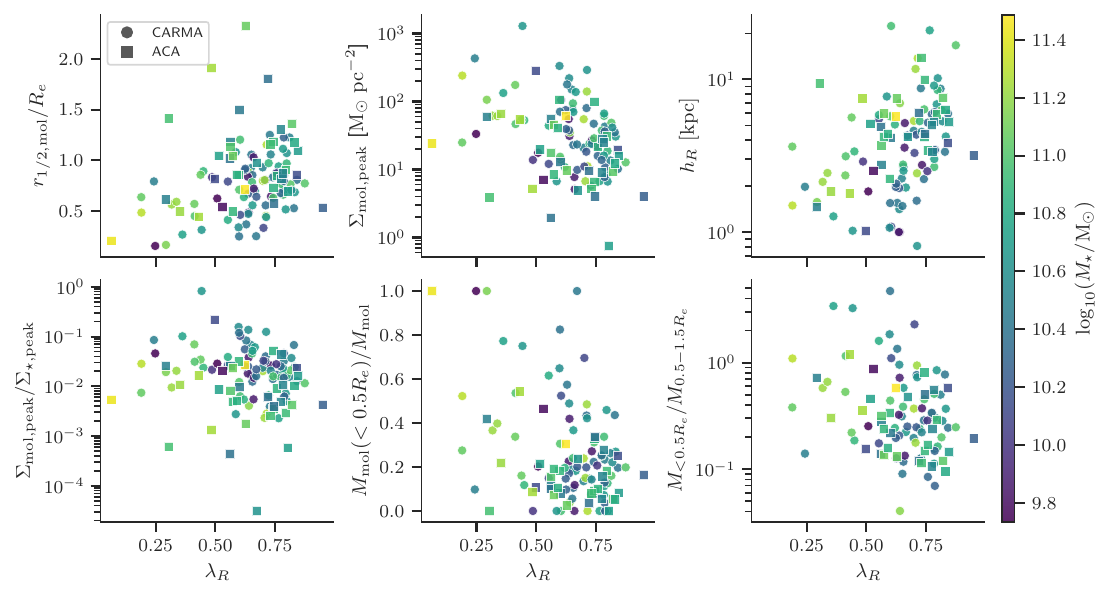}
    \caption{Resolved molecular-gas extent, intensity, and concentration as functions of \lambdar{}. Points are colored by Falc\'on-Barroso stellar mass; circles denote CARMA and squares denote ACA. The panels show molecular half-mass radius normalized by \Reff{}, peak molecular surface density, exponential scale length, the ratio of peak molecular to peak stellar surface-density amplitudes, molecular mass fraction within $0.5\Reff$, and the inner-to-outer molecular mass ratio. Lower-\lambdar{} galaxies have smaller, more centrally concentrated molecular-gas distributions with higher peak densities at similar total molecular mass.}
    \label{fig:profile_stats}
\end{figure*}

Figure~\ref{fig:profile_stats} and Table~\ref{tab:resolved_corr} show that molecular half-mass radius and exponential scale length increase with \lambdar{}, while peak $\Sigma_{\rm mol}$, central mass fraction, and the inner-to-outer mass ratio decrease. Lower-\lambdar{} galaxies thus tend to have smaller, more centrally concentrated molecular-gas distributions with higher peak surface densities. For the same 115 galaxies, neither the molecular mass summed from the resolved profiles ($\rho=0.084$, $p=0.37$) nor the integrated iEDGE molecular mass shows a statistically significant relation with \lambdar{}. All seven structural correlations retain their signs and remain statistically significant when we control for the molecular mass summed over the detected annuli.

\begin{deluxetable*}{lccccccc}[htbp]
\tablecaption{Resolved CO correlations with \lambdar{}.\label{tab:resolved_corr}}
\tablehead{\colhead{Quantity} & \colhead{$N$} & \colhead{$\rho$} & \colhead{$p$} & \colhead{$\rho_{\rm ring}$} & \colhead{$p_{\rm ring}$} & \colhead{$\rho_{\rm coverage}$} & \colhead{$p_{\rm coverage}$}}
\startdata
$r_{1/2,{\rm mol}}/R_e$ & 115 & $+0.275$ & $0.0030$ & $+0.177$ & $0.059$ & $+0.287$ & $0.0022$ \\
$\Sigma_{{\rm mol,peak}}$ & 115 & $-0.338$ & $2.2\times10^{-4}$ & $-0.435$ & $1.3\times10^{-6}$ & $-0.475$ & $1.2\times10^{-7}$ \\
$h_R$ [kpc] & 111 & $+0.418$ & $5.0\times10^{-6}$ & $+0.377$ & $5.0\times10^{-5}$ & $+0.376$ & $6.1\times10^{-5}$ \\
$h_R/R_e$ & 111 & $+0.276$ & $0.0034$ & $+0.268$ & $0.0047$ & $+0.320$ & $7.4\times10^{-4}$ \\
$\Sigma_{{\rm mol,peak}}/\Sigma_{\star,{\rm peak}}$ & 115 & $-0.190$ & $0.042$ & $-0.236$ & $0.012$ & $-0.288$ & $0.0021$ \\
$M_{\rm mol}(<0.5R_e)/M_{\rm mol}$ & 115 & $-0.244$ & $0.0085$ & $-0.204$ & $0.029$ & $-0.292$ & $0.0018$ \\
$M_{<0.5R_e}/M_{\rm 0.5-1.5R_e}$ & 101 & $-0.265$ & $0.0074$ & $-0.222$ & $0.026$ & $-0.337$ & $7.0\times10^{-4}$ \\
$\log M_{\rm mol,res}$ & 115 & $+0.084$ & $0.370$ & $-0.129$ & $0.173$ & $-0.122$ & $0.200$ \\
\enddata
\tablecomments{The first partial correlation controls for the number of detected radial bins. The final pair of columns jointly controls for ring count, CARMA or ACA survey, and angular resolution divided by \Reff{}. Together, these quantities represent observational sensitivity and physical CO extent in the test of robustness to coverage. The molecular and stellar peaks entering $\Sigma_{{\rm mol,peak}}/\Sigma_{\star,{\rm peak}}$ are measured independently and may occur at different radii. Several profile metrics share the same annular measurements and are consequently correlated.}
\end{deluxetable*}

The CARMA and ACA subsets give the same correlation sign for every structural metric available in both surveys. In the smaller ACA subset, the peak surface-density correlation is negative in the unadjusted test ($\rho=-0.246$, $p=0.15$) and reaches nominal significance after controlling for detected-ring count (partial $\rho=-0.385$, $p=0.022$). In the pooled sample, the scale-length and peak-density correlations remain significant under the coverage controls described above. The central mass fraction and inner-to-outer ratio also retain negative correlations, and the half-mass relation becomes marginal when ring count alone is held fixed.

\citet{villanueva2021} found $l_{\rm mol}=(0.89\pm0.04)l_\star$ from exponential fits to the molecular and stellar surface-density profiles of EDGE--CALIFA galaxies. This close correspondence motivates testing whether the physical $h_R$ trend with \lambdar{} partly follows the overall size of the galaxies. Normalizing the molecular scale length by \Reff{} reduces its correlation with \lambdar{} from $\rho=0.418$ to $\rho=0.276$ ($p=0.0034$). The relation remains significant after jointly controlling for detected-ring count, survey, and beam size relative to \Reff{} ($\rho=0.320$, $p=7.4\times10^{-4}$). The weaker correlation after normalizing by \Reff{} indicates that overall galaxy size contributes to the physical $h_R$ relation. The remaining $h_R/R_e$ correlation shows that molecular disks also become more extended relative to the stellar body toward larger \lambdar{}.

Peak stellar surface density also decreases with \lambdar{} ($\rho=-0.387$, $p=7.6\times10^{-6}$), raising the possibility that the higher molecular peaks at low \lambdar{} simply reflect denser stellar centers. We test this scaling using $\Sigma_{{\rm mol,peak}}/\Sigma_{\star,{\rm peak}}$, for which a constant value across \lambdar{} would indicate that the molecular and stellar peaks change proportionally. The ratio has a weaker negative correlation among the 115 galaxies with detected profiles ($\rho=-0.190$, $p=0.042$), which strengthens after controlling for ring count, survey, and relative beam size ($\rho=-0.288$, $p=0.0021$). The persistent ratio trend indicates that the molecular peak increases relative to the stellar peak toward lower \lambdar{}.

\subsection{Stellar--molecular gas kinematic alignment}

\begin{figure*}[htbp]
    \centering
    \includegraphics[width=0.92\textwidth]{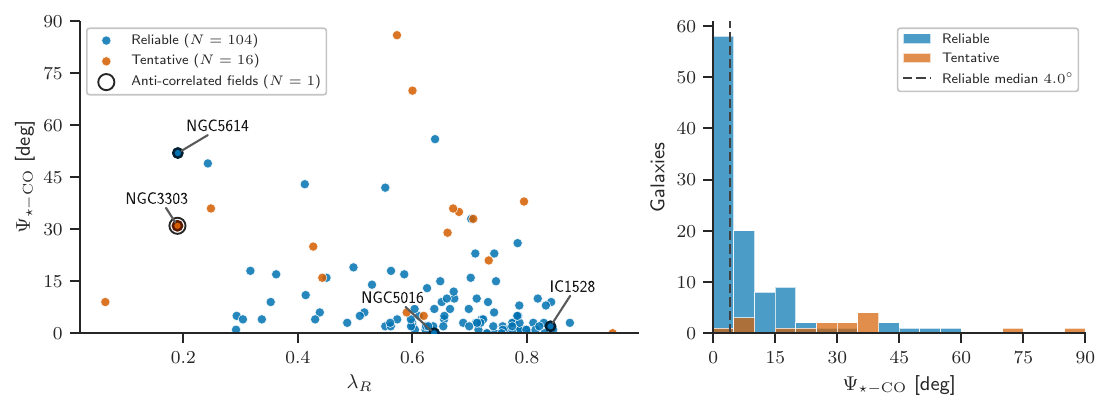}
    \caption{Stellar--CO axial kinematic misalignment. The left panel shows $\Psi_{\star-{\rm CO}}$ against \lambdar{}, and the right panel gives its distribution. Colors distinguish reliable and tentative PA pairs, and labels identify the four galaxies shown in Figure~\ref{fig:misalignment_candidates}. The large open circle marks NGC~3303, the single galaxy with a stable anticorrelation between the matched velocity fields; its PA quality is tentative. The dashed line in the right panel gives the median of the reliable sample. Stellar and molecular axes are usually aligned, with larger offsets occurring toward lower \lambdar{}.}
    \label{fig:misalignment}
\end{figure*}

Applying the central-CO and fit-reliability criteria defined in Section~\ref{sec:pa_methods} yields 120 usable stellar--CO PA pairs, of which 104 have reliable PA constraints for both tracers. Figure~\ref{fig:misalignment} shows that the two kinematic axes are usually aligned, with a median axial offset of $5.0^\circ$ for the full usable sample and $4.0^\circ$ for the reliable pairs. Fourteen galaxies exceed $30^\circ$, including six reliable measurements, and two tentative measurements exceed $60^\circ$. The predominance of small offsets shows that the resolved molecular disks generally share the projected stellar rotation axis.

Misalignment increases toward lower stellar angular momentum ($\rho=-0.397$, $p=7.3\times10^{-6}$). PA uncertainty also grows toward lower \lambdar{} and could broaden the measured offsets, an effect left in place by the reliability cut because its axis-contrast criterion is uncorrelated with \lambdar{}. After controlling directly for PA uncertainty, the relation remains significant in the full sample (partial $\rho=-0.354$, $p=7.8\times10^{-5}$) and among reliable pairs (partial $\rho=-0.317$, $p=0.0011$). Galaxies above the conventional $30^\circ$ threshold have a median \lambdar{} of 0.587, compared with 0.681 for aligned galaxies.

The directed PA separation exceeds $90^\circ$ for 11 preliminary counter-rotation candidates, of which the independent-bin field comparison rejects ten as co-rotating and retains NGC~3303 as the only anticorrelated system. Its correlation remains negative after removal of any individual stellar bin, although its CO axis-contrast ratio of 0.40 places it in the tentative PA class and leaves the sample without a reliable counter-rotator.

\begin{figure*}[htbp]
    \centering
    \includegraphics[width=\textwidth]{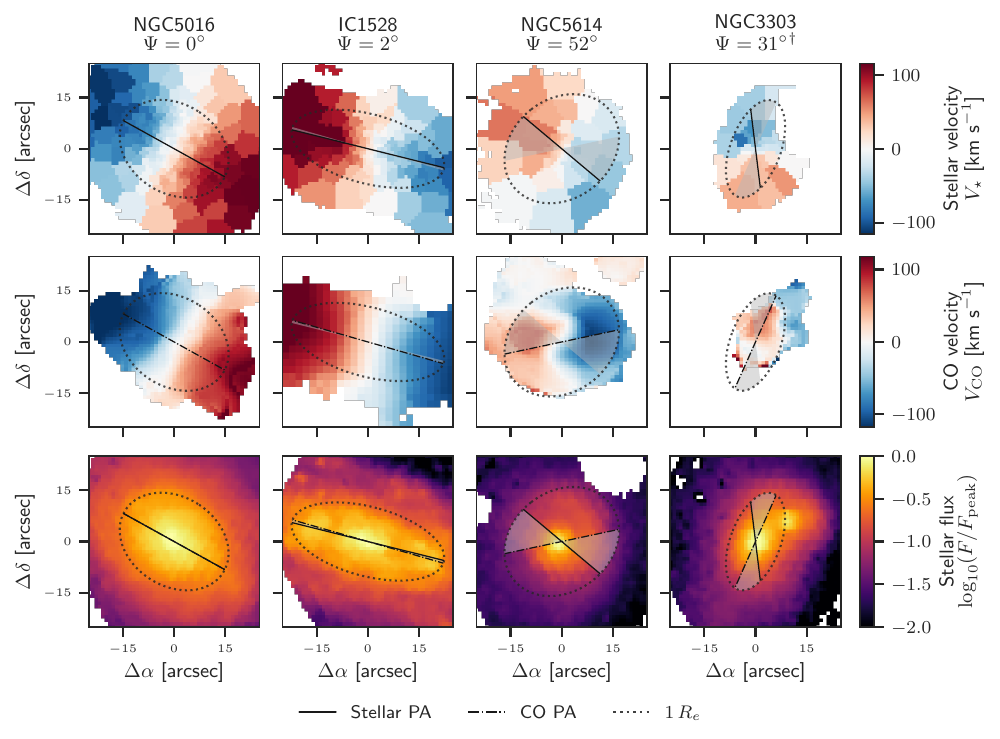}
    \caption{Representative stellar and CO velocity fields used for the kinematic-PA analysis. From left to right, NGC~5016 and IC~1528 are closely aligned, NGC~5614 has a reliable $52^\circ$ axial offset, and NGC~3303 is the tentative anticorrelation candidate. Stellar velocity, CO velocity, and stellar flux are shown from top to bottom over a common $\pm25\arcsec$ field. Within the dotted one-\Reff{} ellipse, the gray wedge marks the axial PA offset in every row. The stellar and CO rows show only their corresponding wedge boundary, whereas the flux row shows both; each velocity row shares a color scale across the four galaxies. Daggers mark tentative PA quality. These examples show why directed PA differences require direct comparison of the velocity fields before counter-rotation can be inferred.}
    \label{fig:misalignment_candidates}
\end{figure*}

Figure~\ref{fig:misalignment_candidates} compares the stellar and CO velocity fields of representative aligned and misaligned systems, including the tentative anticorrelation and irregular stellar morphology of NGC~3303.

\section{Discussion}\label{sec:discussion}

Stellar \lambdar{} reflects the orbital structure built over a galaxy's history, and molecular gas traces the material available for future star formation. Simulations associate low stellar angular momentum with a history of mergers, orbital heating, and early quenching that prevents the later addition of high-angular-momentum stars \citep{lagos2017}. Comparisons of isolated and non-isolated disk galaxies in the TNG100 realization of the IllustrisTNG simulation further connect stellar specific angular momentum more closely to gas richness than to isolation alone \citep{sorgho2026}. Observations place most galaxies on the local star-forming main sequence at large \lambdar{} and locate the largest decline in \lambdar{} among massive galaxies below the sequence \citep{fraser-mckelvie2021}. Our results connect this stellar structure to the molecular reservoir, which increases with \lambdar{} across the integrated sample and changes in radial distribution and kinematic alignment within the resolved sample.

\subsection{Molecular gas content and quenching}

The positive \lambdar{}--$M_{\rm mol}$ correlation extends the early-type result of \citet{young2011}, who detected CO in 2 of 36 slow rotators and 54 of 223 fast rotators, corresponding to detection rates of $6\pm4$\% and $24\pm3$\%. The deficit among slow rotators persisted in samples matched by velocity dispersion or dynamical mass, and the censored analysis presented here follows molecular content continuously across a broader range of galaxy types. Stellar mass decreases toward larger \lambdar{}, even though more massive galaxies tend to contain more molecular gas. This covariance would tend to work against the observed positive relation, which persists after we account for stellar mass.

The positive correlation between \lambdar{} and ellipticity is expected for projected stellar kinematics, since it reflects both the intrinsic flattening of rotation-dominated disks and their viewing angles. We do not interpret ellipticity as an independent evolutionary variable. Repeating the integrated rank tests with the FB19 deprojected estimate preserves the molecular-content correlations and the SFE null, indicating that projection alone does not produce these results.

Part of the positive \lambdar{}--$M_{\rm mol}$ association is shared with morphology and evolutionary state, with quenching class and light-weighted age providing related measures of the latter. Gas-rich, younger spirals near the star-forming sequence populate the high-\lambdar{} end, with older early-type or retired systems concentrated at lower \lambdar{} and $f_{\rm mol}$. This population distribution agrees with results from the Sydney--AAO Multi-object Integral Field Spectrograph (SAMI) Galaxy Survey and MaNGA, in which large \lambdar{} is common across the local main sequence and declines most strongly among massive galaxies late in the transition \citep{graham2018,fraser-mckelvie2021}.

In the mass-controlled regressions, adding morphology or quenching class reduces the \lambdar{} coefficient by 47\% and 63\%, respectively, and adding light-weighted age reduces it by 29\% within the age-overlap sample. The \lambdar{} coefficient remains significant in all three models, showing that a residual \lambdar{}--$M_{\rm mol}$ association persists after morphology, quenching class, or age is included.

The fitted SFE coefficient is consistent with zero, and its 95\% interval permits a systematic change in depletion time of up to a factor of 1.7 across the central half of the \lambdar{} distribution. Extending the fitted relation to the sparsely populated endpoints increases this bound to a factor of five. The data thus leave room for a modest effect from morphological quenching \citep{martig2009,davis2014}, with larger changes permitted over the full range. Resolved central depletion times in low-\lambdar{} galaxies would provide a more direct test of that mechanism. At the low emission-line equivalent widths of the retired classes, H$\alpha$ provides a limited measure of current star formation because the remaining emission is weak and may include ionization by evolved stellar populations. The long depletion times in Figure~\ref{fig:quenching_stages} should be regarded as H$\alpha$-based estimates whose values are uncertain and may change substantially when the SFR is measured with other star-formation tracers.

Gas-phase metallicity correlates with stellar mass, but its narrow dynamic range and substantial residual scatter prevent that covariance from producing a detectable relation with \lambdar{}. The metallicity--\lambdar{} correlation also remains insignificant after controlling for stellar mass. Consequently, the metallicity measurements do not distinguish fresh inflow that dilutes the gas from starvation that permits continued enrichment after inflow subsides. Outflows and strong-line calibration uncertainties further complicate this comparison, and H~I measurements and environmental information would better distinguish these supply histories.

\subsection{Molecular gas structure and galaxy growth}

Within the resolved CO sample, galaxies with lower \lambdar{} have smaller and more centrally concentrated molecular-gas reservoirs at comparable total molecular mass. This trend is measured primarily among CO-bright, main-sequence fast rotators and cannot yet be extended to gas-poor retired galaxies or true slow rotators. Part of the physical scale-length relation follows the increase in optical size across the sample, with the significant $h_R/R_e$ correlation showing that \lambdar{} also tracks the molecular distribution relative to the stellar body.

Internal non-axisymmetric structure and external interactions can transport angular momentum, and compaction models associate this loss with a dense gas phase preceding inside-out quenching \citep{tacchella2016,arriagada_neira2025}. The higher peak molecular surface densities at low \lambdar{} are compatible with such a compact phase. Establishing whether these structural trends mark a progression toward inside-out quenching requires resolved star-formation measurements and CO profiles across the retired slow-rotator population, which is sparsely represented in the present sample. If local depletion times are comparable, the extended molecular disks at high \lambdar{} would sustain star formation over a larger radial range, and the compact disks at lower \lambdar{} would favor more centrally concentrated growth.

The resolved trends also connect to angular-momentum-regulated disk models, in which the stability parameter $q=j\sigma/(GM)$, where $j$ is the baryonic specific angular momentum, $\sigma$ is the gas velocity dispersion, and $M$ is the baryonic mass, links baryonic specific angular momentum to atomic-gas fraction in isolated disks \citep{obreschkow2016}. Molecular disks follow a $j_{\rm H_2}$--$M_{\rm H_2}$ relation that is only partly described by disk stability \citep{geesink2025}. Since \lambdar{} is an aperture-based proxy for projected stellar specific angular momentum, a quantitative comparison with these relations requires direct stellar and molecular measurements of $j$. Such measurements can establish whether the increasing CO scale length also corresponds to greater $j_{\rm H_2}$.

\subsection{Stellar and molecular gas alignment}

Most resolved molecular disks share the projected stellar rotation axis, a geometry produced by internal retention as well as by accreted gas that arrived coherently or has since settled. Six of the 104 reliable pairs have axial offsets above $30^\circ$ (6\%). For context, \citet{davis2011} found offsets above $30^\circ$ in 9 of 38 CO-mapped ATLAS$^{\rm 3D}$ early-type galaxies ($24\pm7$\%), using directed angles that count counter-rotation as a large offset. Our axial statistic treats co- and counter-rotating fields with the same axis as aligned. Using ionized gas and a lower $16^\circ$ threshold, \citet{barrera-ballesteros2015} found stellar--gas misalignment in 42\% of interacting CALIFA galaxies and 10\% of non-interacting controls. Our PA sample contains only four early types among the 120 usable pairs and was not selected for interactions. These differences in sample selection may contribute to the lower fraction measured here.

Lower-\lambdar{} galaxies have more compact CO and larger stellar--molecular PA offsets. An interaction could heat the stellar orbits as it delivers or torques the gas, and a dynamically hot system may retain accreted material with a different angular-momentum vector. Non-axisymmetric structure, warps, and projection also contribute to global PA offsets. NGC~3303 illustrates the interaction pathway as one component of Arp~192, which \citet{barrera-ballesteros2015} classify as an interaction-stage-2 binary containing two nuclei separated by approximately 5~kpc within a common disk-like structure with prominent tidal features. Their CALIFA analysis finds nearly $180^\circ$ stellar--ionized-gas counter-rotation and a strongly distorted ionized-gas velocity field, consistent with the tentative stellar--CO anticorrelation measured here and with kinematic disturbance across multiple gas phases.

\subsection{Evolutionary interpretation}

Across the integrated sample, galaxies with larger \lambdar{} tend to have higher sSFR. Among galaxies with light-weighted age measurements, younger populations also tend to have larger \lambdar{} at fixed stellar mass. Similarly, we can use the quenching stages to search for evolutionary trends, although we note that the QnR, cQ, and MX classes occupy strongly overlapping ranges of \lambdar{}, light-weighted age, molecular gas fraction, and depletion time despite their different spatial H$\alpha$ patterns, so their relative ordering should not be interpreted as a unique temporal sequence. Taken more broadly, the intermediate classes have lower gas fractions and older stellar populations than SF galaxies while retaining similarly large \lambdar{}. The largest differences in \lambdar{} and depletion time occur between MX and nR, and both retired classes combine lower \lambdar{} with longer depletion times.

The integrated CO results separate the gas-supply and efficiency aspects of this sequence: at fixed stellar mass, galaxies with larger \lambdar{} contain more molecular gas, while the SFE coefficient remains consistent with zero across the same kinematic range. Across the quenching stages, $\mathrm{SFE}_{\rm mol}=t_{\rm dep}^{-1}$ declines, with the strongest change occurring in the nearly and fully retired classes. This late-stage behavior agrees with EDGE studies in which molecular-gas depletion dominates the initial departure from the star-forming main sequence, while reduced SFE becomes increasingly important toward retired or red-sequence systems \citep{colombo2020,villaneuva2024,colombo20252,teng2026}. The classification and efficiency measurement share a dependence on H$\alpha$: weaker emission both moves a galaxy toward the retired classes and lowers its H$\alpha$-based SFR, thereby increasing $t_{\rm dep}$. This stage dependence is consequently descriptive and cannot independently establish a quenching mechanism.

Within the CO-bright resolved subset, lower-\lambdar{} galaxies have shorter molecular scale lengths and higher peak surface densities at similar total molecular mass. In the PA sample, stellar--CO offsets also increase toward lower \lambdar{}. Compact gas and kinematic offsets can accompany inward gas transport, central growth, or dynamical disturbance. Continued star formation in the extended, aligned disks at high \lambdar{} would add stars over a broader radial range and preserve their large \lambdar{}. At lower \lambdar{}, compact gas would direct more of the remaining growth toward the center. The lack of retired slow rotators in the resolved sample leaves this proposed continuation to be tested with resolved CO and star-formation measurements across the full quenching sequence.

The class ordering is consistent with an evolutionary picture in which molecular gas fractions decline and stellar populations age before the largest decreases in inferred star-formation efficiency and luminosity-weighted \lambdar{}. Post-starburst galaxies likewise have a slow-rotator fraction intermediate between star-forming and early-type comparison samples, suggesting that some angular-momentum loss continues after rapid quenching \citep{pardasani2025}. Mergers, secular transport, and the growth of a central component could contribute to the kinematic changes, and repeated dry mergers may continue to reduce stellar angular momentum after star formation has ceased \citep{lagos2017}. The cross-sectional data do not establish the timing of these changes for individual galaxies.

\subsection{Limitations}

The primary \lambdar{} measurement is projected and luminosity weighted, with uncertainties propagated from the reported velocity and dispersion errors. Flux and aperture-geometry systematics, inclination, and anisotropy are outside the formal error budget, and the secondary FB19 Appendix-A deprojection relies on assumptions about intrinsic shape and anisotropy. The aperture-based \lambdar{} is a proxy for projected stellar specific angular momentum; directly measuring $j=J/M$ requires integration of the angular-momentum and mass distributions and would benefit from kinematic modeling at higher spatial and spectral resolution than is available here.

Changes in the relative light from a fading disk and an older bulge can alter \lambdar{} even if the stellar orbits remain fixed. The light-weighted ages used here do not provide a mass-weighted orbital decomposition of the bulge and disk. Schwarzschild models of 300 CALIFA galaxies provide a more direct decomposition into cold, warm, and hot stellar orbital components \citep{zhu2018}. Matching these orbital fractions to the EDGE molecular-gas measurements would test whether the gas-content and structural relations found here follow the cold rotating component or the buildup of warm and hot orbits, reducing the projection and luminosity-weighting ambiguities inherent to \lambdar{}.

The molecular quantities adopt a fixed Galactic CO-to-H$_2$ conversion factor \citep{bolatto2013}, although resolved studies often find lower $\alpha_{\rm CO}$ values toward galaxy centers \citep{sandstrom2013,israel2020,teng2022,teng2023,denbrok2023}. A lower central conversion factor would reduce the inferred central molecular masses and yield less concentrated profiles. If this reduction is strongest among the compact, lower-\lambdar{} galaxies, the fixed conversion factor would overstate the peak-density and concentration trends and understate their molecular extent. The same correction would imply shorter central depletion times.

Sample coverage imposes a separate limitation. The resolved sample includes one galaxy below $\lambdar=0.1$ and few quenched systems, restricting its structural and alignment trends primarily to CO-bright fast rotators. Interpreting CO extent as the radial distribution of future stellar growth also assumes that local depletion time has no systematic dependence on \lambdar{}. Spatially resolved conversion factors that account for metallicity and local ISM conditions, together with depletion-time measurements across a broader range of \lambdar{}, are needed to test this interpretation.

The cross-sectional data constrain population associations without determining an evolutionary ordering or a causal role for \lambdar{}. Environment is absent from the analysis because no homogeneous central--satellite or halo-mass catalog has yet been matched across the integrated CO sample, and such a match is required before environment can enter the censored regression.

\section{Conclusions}\label{sec:conclusions}

We have combined CALIFA V1200 stellar kinematics with iEDGE CO measurements from CARMA, ACA, and APEX, including resolved CARMA and ACA observations, to test how \lambdar{} relates to the amount of molecular gas, its star-formation efficiency, and its radial and kinematic organization. The integrated analysis retains CO non-detections, and the resolved measurements distinguish the amount of molecular gas from its distribution. Our main conclusions are as follows.

\begin{enumerate}
    \item Integrated molecular content increases with \lambdar{} when all 181 detections and 83 upper limits are included. At fixed stellar mass, the fitted relation corresponds to a factor of approximately six across the central half of the \lambdar{} distribution. Morphology, quenching class, and light-weighted age account for much of this relation, although a significant \lambdar{} coefficient is retained in each adjusted analysis.
    \item We find no statistically significant relation between molecular star-formation efficiency and \lambdar{}, with the 95\% interval limiting the corresponding depletion-time change to a factor of 1.7 across the interquartile range. Modest SFE suppression associated with morphological quenching remains compatible with this constraint.
    \item Across the adopted quenching-stage ordering, the intermediate classes have lower molecular gas fractions and older stellar populations than the star-forming class, yet retain comparably high \lambdar{}. The largest differences in depletion time and luminosity-weighted \lambdar{} occur between the mixed and nearly retired classes.
    \item Galaxies with larger \lambdar{} have more extended and less centrally concentrated molecular-gas reservoirs at comparable total molecular mass. Scale lengths increase both in physical units and relative to \Reff{}, while peak surface density and central molecular mass fraction decrease, and these relations survive controls for profile coverage, survey, and beam size. The result applies to a CO-bright resolved subset containing 114 integrated detections and one upper limit, which largely excludes the gas-poor galaxies that define the integrated gas-content relation.
    \item The stellar and CO kinematic axes are typically well-aligned, with a median offset of $5.0^\circ$. Six of 104 reliable pairs exceed $30^\circ$, and the offset increases toward lower \lambdar{} after controlling for stellar-PA uncertainty. NGC~3303 is the only galaxy with a stable anticorrelation between the velocity fields. Its irregular CO kinematics and tentative PA quality preclude a reliable counter-rotation classification.
\end{enumerate}

Together, these results connect \lambdar{} to molecular-gas supply in the integrated population and to gas structure in the resolved subset. Larger \lambdar{} corresponds to a larger molecular reservoir globally and to more extended, closely aligned CO disks among galaxies with resolved detections, conditions that may support continued disk growth. At lower \lambdar{}, molecular reservoirs are smaller globally and the resolved CO is more compact or misaligned, potentially directing the remaining growth toward the center or accompanying dynamical transformation. Resolved CO and star-formation measurements of quenched slow rotators, supplemented by H~I and $j_{\rm H_2}$, can determine whether these population trends trace a common evolutionary progression.

\section{Data and Software Availability}

The Falc\'on-Barroso stellar-kinematic and EDGE--CALIFA molecular-gas measurements are available through the releases cited in Sections~\ref{sec:data} and \ref{sec:methods}. 

\software{Astropy \citep{astropy2022}, \texttt{edge\_pydb} \citep{wong2024}, Matplotlib \citep{hunter2007}, NumPy \citep{harris2020}, \texttt{pafit} \citep{Krajnovic2006}, SciPy \citep{virtanen2020}, statsmodels \citep{seabold2010}}

\begin{acknowledgments}

This study makes use of data from the Calar Alto Legacy Integral Field Area (CALIFA) survey, based on observations collected at the Centro Astron\'omico Hispano Alem\'an (CAHA) at Calar Alto, which is operated jointly by the Max-Planck-Institut f\"ur Astronomie and the Instituto de Astrof\'isica de Andaluc\'ia (CSIC).

N.E., K.D.F., and T.W. acknowledge support from NSF grant AST-2307440.
A.D.B. and Y.-H.T. acknowledge funding support from NSF grant AST-2307441.
S.F.S. acknowledges the support by the CBF-2025-I-236 project granted by the Secretaría de Ciencia, Humanidades, Tecnología e Innovación (SECIHTI) of the Mexican Federal Government, the UNAM-DGAPA-PAPIIT IT102525 project, and financial support from the Spanish Ministry of Science, Innovation, and Universities (MICIU) through PID2025-174546NB-I00 (TRAMWAYS project).
J.M-L. Acknowledges scholarship from ANID-Subdirección de Capital Humano/Doctorado Nacional/2023/21230541.
V.V. acknowledges support from the Comité ESO Mixto 2024 and from the ANID BASAL project FB210003.
D.C. gratefully acknowledges the Collaborative Research Center 1601 (SFB 1601 sub-project B3) funded by the Deutsche Forschungsgemeinschaft (DFG, German Research Foundation) – 500700252. 
D.C. and H.K. acknowledges support from the Deutsche Forschungsge-meinschaft (DFG, German Research Foundation) under Germany’s Excellence Strategy EXC 3037 – 533607693 – Our Dynamic Universe.
\end{acknowledgments}

\bibliographystyle{aasjournalv7}
\bibliography{references}

\end{document}